\documentclass[prl,twocolumn,superscriptaddress,amsmath,amssymb,longbibliography]{revtex4-2}

\usepackage{graphicx}
\usepackage{xcolor}
\usepackage{bm}
\usepackage{mathtools}
\usepackage{amsthm}
\newtheorem{theorem}{Theorem}
\usepackage[colorlinks=true,linkcolor=blue,citecolor=blue,urlcolor=blue]{hyperref}

\newcommand{\ket}[1]{|#1\rangle}
\newcommand{\bra}[1]{\langle #1|}
\newcommand{\ketbra}[2]{|#1\rangle\langle #2|}
\newcommand{\GHZ}{\mathrm{GHZ}}
\newcommand{\Tr}{\mathrm{Tr}}
\newcommand{\zb}{\bar z}
\newenvironment{dataavailability}{\section*{Data and code availability}}{}

\begin{document}

\title{Exact Entanglement Depth of Noisy GHZ States}

\author{Liuke Lyu}
\affiliation{Department of Physics, University of Toronto, Toronto, Ontario M5S 1A7, Canada}

\date{\today}

\begin{abstract}
Every major quantum platform now prepares Greenberger--Horne--Zeilinger (GHZ) states of tens to over a hundred qubits. Noise pushes many of them below fidelity $1/2$, the line for certifying genuine multipartite entanglement. How much entanglement do they still contain? The natural measure is the entanglement depth: the size of the largest entangled block a state requires. Even for a GHZ state in white noise, the depth was known exactly only at its two extremes, full separability and genuine multipartite entanglement. I find the exact white-noise threshold for every depth $k$ and every number of qubits $N$. It is the optimum of a small linear program. The dual solution is a measurable witness, and the primal solution is a decomposition that meets it exactly. At large $N$ the depth follows a universal staircase set by the binary entropy. An exact convex criterion extends the result to states diagonal except for the GHZ coherence (single-coherence X states), including GHZ states under local depolarizing, dephasing and amplitude-damping noise. On published raw data, these witnesses certify large depth where fidelity certifies none: depth at least 29 of 100 qubits, at fidelity $0.07$.
\end{abstract}

\maketitle

\noindent\textbf{Introduction}---Greenberger--Horne--Zeilinger (GHZ) states~\cite{GHZ1989} are the workhorse benchmark of multiqubit hardware. Trapped ions~\cite{Monz2011,Moses2023}, Rydberg arrays~\cite{Omran2019} and superconducting processors~\cite{Song2019,Wei2020,Mooney2021,Kam2024,Bao2024,BigCats2025} all report them, now with up to 120 qubits~\cite{BigCats2025}. The established performance metric is the fidelity $F$ with the target state. $F>1/2$ certifies genuine $N$-party entanglement~\cite{Sackett2000,SeevinckUffink2001,TothGuhne2005}, while $F\le 1/2$ certifies nothing at all. Large devices, however, often operate below this line before post-selection or error mitigation: the released raw 100-qubit data of Ref.~\cite{BigCats2025} have $F=0.07$, yet they still show a clear GHZ parity oscillation. How much entanglement did the device actually make? The natural answer is the entanglement depth~\cite{SorensenMolmer2001,GuhneTothBriegel2005}. A state is $k$-producible if it is a mixture of pure states, each a product of blocks of at most $k$ qubits; different members of the mixture may use different blocks. Its entanglement depth $D(\rho)$ is the smallest such $k$. $D\geq k+1$ thus rules out every model in which the device only made entangled blocks of at most $k$ qubits. Depth is also the resource behind quantum-enhanced sensing, since $k$-producible states cannot exceed a quantum Fisher information of order $Nk$~\cite{Hyllus2012,Toth2012}. The simplest test case is the white-noise GHZ state
\begin{equation}
\rho(x)=x\,\ketbra{\GHZ_N}{\GHZ_N}+(1-x)\,\frac{I}{2^N},
\label{eq:rho}
\end{equation}
where $x=1-p$ is the GHZ weight and $p$ the noise strength. Its depth thresholds were known exactly only at the two ends: $k=1$ (full separability), from Dür and Cirac~\cite{DurCirac2000}, and $k=N-1$ (biseparability), from G\"uhne and Seevinck~\cite{GuhneSeevinck2010}. In between, there are one-sided criteria~\cite{HongGaoYan2021,Lu2018,Ren2021} and numerical bounds at $N\le6$~\cite{Filippov2013,Wu2024}; the exact thresholds known for separability into at least $(N+1)/2$ blocks~\cite{ChenJiangXu2018} count blocks, not their size, and so do not fix the depth. How much white noise can a GHZ state take before its depth drops to $k$?

\begin{figure}[t]
\centering
\includegraphics[width=\linewidth]{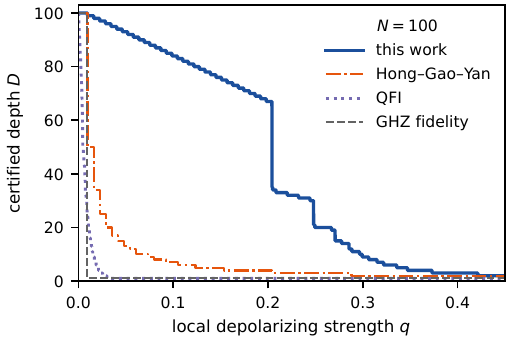}
\caption{\textbf{Certified entanglement depth of noisy GHZ states, criterion by criterion.}
Local depolarizing noise of strength $q$ on each of $N=100$ qubits: certified depth $D$ against $q$ for this work (solid blue), which is the exact depth (the zero-tilt case of Theorem~\ref{thm:xstate}, SM Corollary~1), the uniform cut weights of Hong, Gao and Yan~\cite{HongGaoYan2021} (dash-dotted orange), the quantum Fisher information (QFI) with the collective spin $J_z$~\cite{Hyllus2012,Toth2012} (dotted purple) and the GHZ fidelity (dashed grey). Depth 1 means that nothing is certified. Details in SM Sec.~\ref{sm:criteria}.}
\label{fig:criteria}
\end{figure}

In this Letter, I answer this question exactly, for every $N$ and $k$. First, I show that the threshold is the optimum of a small linear program (LP) over cuts and partitions. Its dual gives a witness built from two measurements that GHZ experiments already perform, and its primal gives an explicit $k$-producible decomposition at the threshold, so the two bounds meet. Second, I prove a universal law at large $N$: the depth drops to $N/m$ only when the GHZ weight reaches $2^{-N[1-H(1/m)]}$, with $H$ the binary entropy. A GHZ weight exponentially small in $N$ thus still leaves a depth proportional to $N$. Third, a convex program decides the depth of every single-coherence X state, which is diagonal except for the GHZ coherence [Eq.~\eqref{eq:scx}]; GHZ states take this form under local depolarizing, dephasing and amplitude-damping noise. The witness certifies far more depth than fidelity, the quantum Fisher information or uniform cut weights (Fig.~\ref{fig:criteria}). On published raw data below $F=1/2$, it certifies large depth where fidelity certifies none, e.g., $D\geq 29$ of 100 superconducting qubits at $F=0.07$ (Table~\ref{tab:experiment}).

\begin{figure*}[t]
\centering
\includegraphics[width=0.92\linewidth]{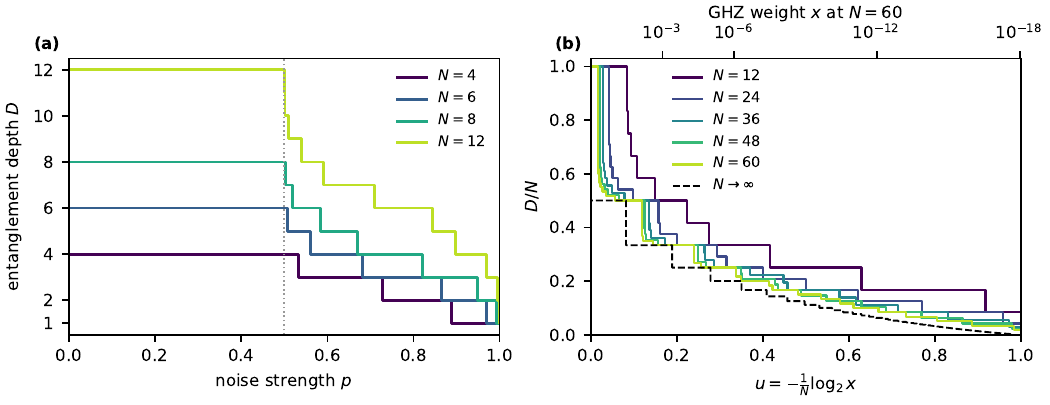}
\caption{\textbf{Exact entanglement depth of white-noise GHZ states.}
(a)~Entanglement depth $D$ of $\rho$, Eq.~\eqref{eq:rho}, against the noise strength $p=1-x$ for $N=4$, 6, 8 and 12 (colors), from the exact thresholds of Eq.~\eqref{eq:threshold}. The dotted line marks $p=1/2$: $D=N$ to its left and drops by one at each threshold to its right, down to $D=1$ for $p\geq1-2/(2^N+2)$.
(b)~$D/N$ against the decay of the GHZ weight $x=1-p$ per qubit, $u=-\frac1N\log_2x$ (top axis: $x$ at $N=60$), for $N=12$, 24, 36, 48, 60 (colors), approaching from above the proved $N\to\infty$ staircase (dashed), Eq.~\eqref{eq:law}. All thresholds are exact rational LP certificates.}
\label{fig:main}
\end{figure*}

\textbf{Cuts and partitions}---Two combinatorial sets determine the threshold. Let $\mathcal A$ be the set of the $2^{N-1}-1$ nontrivial unordered bipartitions (cuts) $A|A^c$ of the $N$ qubits; for each cut $A\in\mathcal A$, let $z_A\in\{0,1\}^N$ be the bit string equal to 0 on $A$ and 1 on $A^c$, and $\zb_A$ its bitwise complement. Let $\mathcal P_k$ be the set of $k$-partitions: partitions $\pi$ of the $N$ qubits into at least two blocks, each of size at most $k$. A cut $A\in\mathcal A$ belongs to $\pi\in\mathcal P_k$, written $A\in\pi$, if $A$ is a union of whole blocks of $\pi$; a partition with $m$ blocks contains $2^{m-1}-1$ cuts. I encode this relation in the $|\mathcal A|\times|\mathcal P_k|$ incidence matrix $M_k$, with entries $(M_k)_{A\pi}=1$ if $A\in\pi$ and $0$ otherwise.

\textbf{Exact threshold}---The first result fixes the threshold for every depth.
\begin{theorem}[Exact white-noise threshold]
\label{thm:threshold}
For $N\geq 2$, $1\le k<N$ and $0\le x\le1$, $\rho(x)$ is $k$-producible if and only if
\begin{equation}
x\;\le\;x^*_k(N)=\frac{2Y^*}{2^N+2Y^*},
\label{eq:threshold}
\end{equation}
where $Y^*(N,k)$ is the common optimum of the dual linear programs
\begin{equation}
\begin{aligned}
Y^*(N,k)&=\max_{\beta\ge0}\big\{\mathbf{1}^\top\beta : M_k\beta\le\mathbf{1}\big\}\\
&=\min_{y\ge0}\big\{\mathbf{1}^\top y : M_k^\top y\ge\mathbf{1}\big\},
\end{aligned}
\label{eq:lp}
\end{equation}
where $\beta$ and $y$ are real vectors of lengths $|\mathcal P_k|$ and $|\mathcal A|$, respectively, and $\mathbf{1}$ is the all-ones vector.
\end{theorem}
\noindent The proof is in SM Sec.~\ref{sm:proof}. The maximum is a fractional packing of $k$-partitions into cuts ($M_k\beta\le\mathbf{1}$); the minimum is a fractional covering of $k$-partitions by weighted cuts ($M_k^\top y\ge\mathbf{1}$). They are the fractional matching and cover numbers of the hypergraph whose vertices are cuts and whose edges are $k$-partitions~\cite{Lovasz1975}, equal by strong LP duality. Both certificates rest on one identity: a pure product state $\psi$ over $\pi$ has $\psi(0^N)\psi(1^N)=\psi(z_A)\psi(\zb_A)$ for every cut $A\in\pi$, since each block contributes the same two amplitudes to both sides. A covering $y$ thus defines the witness
\begin{equation}
\begin{aligned}
W_y={}&\sum_{A\in\mathcal A} y_A\big(\ketbra{z_A}{z_A}+\ketbra{\zb_A}{\zb_A}\big)\\
&-\ketbra{0^N}{1^N}-\ketbra{1^N}{0^N}.
\end{aligned}
\label{eq:witness}
\end{equation}
with $\Tr(W_y\sigma)\geq0$ for every $k$-producible $\sigma$ (SM Lemma~3). On $\rho(x)$, $\Tr(W_y\rho)=2Y(1-x)/2^N-x$ with $Y=\mathbf{1}^\top y$, which for an optimal covering is negative if and only if $x>x^*_k(N)$. Conversely, averaging the block product $\bigotimes_{B\in\pi}(\ket{0_B}+\ket{1_B})/\sqrt2$ over local $Z$ rotations whose phases sum to zero keeps only its GHZ coherence and its populations on block-constant strings (SM Lemma~2). Mixing these states with weights $\beta_\pi$ and adding a diagonal remainder gives $\rho(x)$ for every $x\le x^*_k(N)$ (SM Lemma~4).

To give an explicit example, consider $N=4$ and $k=2$, where $|\mathcal A|=7$ (three $2|2$ cuts and four $1|3$ cuts) and $|\mathcal P_2|=10$ (three pairings of shape $2{+}2$, six partitions of shape $2{+}1{+}1$, and the single-qubit partition $1^4$). Grouping rows and columns accordingly, the $7\times 10$ incidence matrix is
\begin{equation}
\setlength{\arraycolsep}{2.3pt}
M_2=\;
\begin{array}{@{}r@{}}
\scriptstyle 12|34\\
\scriptstyle 13|24\\
\scriptstyle 14|23\\
\noalign{\vskip 0.4pt}
\scriptstyle 1|234\\
\scriptstyle 2|134\\
\scriptstyle 3|124\\
\scriptstyle 4|123
\end{array}
\overset{
\begin{array}{@{}ccc@{\hspace{5pt}}cccccc@{\hspace{5pt}}c@{}}
\multicolumn{3}{@{}c@{}}{\scriptstyle 2{+}2} & \multicolumn{6}{@{}c@{}}{\scriptstyle 2{+}1{+}1} & {\scriptstyle 1^4}\\[-6pt]
\phantom{0}&\phantom{0}&\phantom{0}&\phantom{0}&\phantom{0}&\phantom{0}&\phantom{0}&\phantom{0}&\phantom{0}&\phantom{0}
\end{array}
}{
\left(
\begin{array}{@{}ccc|cccccc|c@{}}
1 & 0 & 0 & 1 & 1 & 0 & 0 & 0 & 0 & 1 \\
0 & 1 & 0 & 0 & 0 & 1 & 1 & 0 & 0 & 1 \\
0 & 0 & 1 & 0 & 0 & 0 & 0 & 1 & 1 & 1 \\
\hline
0 & 0 & 0 & 0 & 1 & 0 & 1 & 0 & 1 & 1 \\
0 & 0 & 0 & 0 & 1 & 1 & 0 & 1 & 0 & 1 \\
0 & 0 & 0 & 1 & 0 & 0 & 1 & 1 & 0 & 1 \\
0 & 0 & 0 & 1 & 0 & 1 & 0 & 0 & 1 & 1
\end{array}
\right)
}\!,
\label{eq:M42}
\end{equation}
where the $2{+}1{+}1$ columns are ordered as $\{12\}\{3\}\{4\}$, $\{34\}\{1\}\{2\}$, $\{13\}\{2\}\{4\}$, $\{24\}\{1\}\{3\}$, $\{14\}\{2\}\{3\}$, $\{23\}\{1\}\{4\}$. The optimal covering $y^*=(1,1,1,0,0,0,0)^\top$ puts weight 1 on each $2|2$ cut, and the optimal packing $\beta^*=(1,1,1,0,\dots,0)^\top$ puts weight 1 on each pairing. Both have value 3, so $Y^*(4,2)=3$ and $x^*_2(4)=3/11$. The witness tests the GHZ coherence against the six strings $0011,1100,0101,1010,0110,1001$. Ref.~\cite{Wu2024} found numerically that $\rho(x)$ is 2-producible up to $x=0.2725$, just below $3/11\approx0.2727$. The uniform covering $y=\mathbf 1$ of Hong, Gao and Yan~\cite{HongGaoYan2021} has $Y=7$ and certifies depth $D>2$ only for $x>7/15$. More generally, the witness~\eqref{eq:witness} belongs to a known family bounding GHZ coherence by populations~\cite{SeevinckUffink2008,GuhneSeevinck2010,Gabriel2010,HongGaoYan2021}, with uniform and 0/1 weights~\cite{HongGaoYan2021,Wu2024} as feasible points of this LP; what I add is the covering condition on general fractional weights, LP optimization, and exactness. Permutation symmetry reduces the LP to partition shapes and cut sizes, and cutting planes with an exact rational LP solver~\cite{Gleixner2016,GleixnerSteffy2020} certify $Y^*$ for every $k$ at $N=300$ in about one CPU-hour (SM Sec.~\ref{sm:sym}).

\textbf{A universal law}---Figure~\ref{fig:main}(a) shows the resulting depth against $p$ for small $N$. $D$ stays $N$ up to $p\approx1/2$, the fidelity threshold, and then falls in steps. At large $N$, the depth drops to $N/m$ at the GHZ weight
\begin{equation}
x^*\simeq2^{-N[1-H(1/m)]},
\label{eq:law}
\end{equation}
where $H(q)=-q\log_2q-(1-q)\log_2(1-q)$ is the binary entropy, and $\simeq$ means that $\frac1N\log_2$ of both sides agree as $N\to\infty$ (SM Sec.~\ref{sm:law}). The exponent counts cuts: up to a factor $2^{O(\log N)}$, $Y^*$ is the number $\sum_{s\le N/m}\binom Ns\approx2^{NH(1/m)}$ of cuts whose smaller side has at most $N/m$ qubits.
The depth is thus set by how fast the GHZ weight decays per qubit, $u=-\frac1N\log_2x$. In this variable the depth curves approach the staircase of Eq.~\eqref{eq:law} from above as $N$ grows [Fig.~\ref{fig:main}(b)]. Its first edge is $1-H(1/3)\approx0.08$: a GHZ weight of $2^{-0.08N}$ still leaves $D\approx N/2$; at $N=100$, $D\geq50$ for every $x>6.41\times10^{-4}$.

\textbf{Exact criterion for single-coherence X states}---Local depolarizing, dephasing and amplitude-damping noise take the GHZ state to a single-coherence X state,
\begin{equation}
\rho=\sum_zp(z)\ketbra zz+c\ketbra{0^N}{1^N}+c^*\ketbra{1^N}{0^N},
\label{eq:scx}
\end{equation}
which is diagonal except for the GHZ coherence $c$.
\begin{theorem}[Single-coherence X states]
\label{thm:xstate}
Let $N\geq2$, $1\le k<N$, and let $\rho$ be the state of Eq.~\eqref{eq:scx}.
Then $\rho$ is $k$-producible if and only if, for each partition $\pi\in\mathcal P_k$ with $m_\pi$ blocks, there exist a weight $c_\pi\geq0$ and tilts $s_\pi\in\mathbb R^{m_\pi}$ such that, for every string $z\in\{0,1\}^N$ (including $0^N$ and $1^N$),
\begin{equation}
\sum_{\pi\in\mathcal P_k} c_\pi=|c|,\qquad\sum_{\pi\in\mathcal P_k}c_\pi\,\mu_\pi(z)\le p(z).
\label{eq:expcone}
\end{equation}
Here, for $z$ block-constant on $\pi$ (one value on each block), the sign vector $t_\pi(z)\in\{\pm1\}^{m_\pi}$ is $+1$ on the blocks where $z$ is 0 and $-1$ where it is 1, and $\mu_\pi(z)=e^{s_\pi\cdot t_\pi(z)}$; for every other $z$, $\mu_\pi(z)=0$.
\end{theorem}
\noindent The proof is in SM Sec.~\ref{sm:xstate}. For example, for $\pi=\{12\}\{34\}$ the block-constant strings are $0000,0011,1100,1111$, $\mu_\pi(0011)=e^{s_{\pi,1}-s_{\pi,2}}$, and $\mu_\pi(0111)=0$. Equation~\eqref{eq:expcone} is a convex feasibility problem over exponential cones, which standard conic solvers decide, and its dual gives linear witnesses. With flip-symmetric populations, $p(z)=p(\zb)$ for every $z$, the tilts can be set to zero, and Eq.~\eqref{eq:expcone} reduces to the LP of Theorem~\ref{thm:threshold} with $p(z_A)$ in place of $(1-x)/2^N$ (SM Corollary~1); this gives the exact depth of GHZ states under any local unital noise that commutes with $Z$ rotations, such as depolarizing or dephasing, also when mixed with white noise. At the two ends $k=1$ and $k=N-1$, Theorem~\ref{thm:xstate} reduces to the single-coherence case of known criteria for general X states (all $\rho(z,\zb)$ allowed) [Ref.~\cite{HaHanKye2019}, Thm.~4.4; Ref.~\cite{HashemiRafsanjani2012}, Eq.~(5)] and GHZ-diagonal states [Ref.~\cite{GuhneSeevinck2010}, Obs.~2], and recovers those for local depolarizing and dephasing noise [Ref.~\cite{SimonKempe2002}, Eqs.~(6)--(7); Ref.~\cite{HeinDurBriegel2005}, Sec.~IV; Ref.~\cite{SeevinckUffink2008}, Eqs.~(84)--(85)]. Local amplitude damping of strength $\gamma$, by contrast, breaks the flip symmetry, so Theorem~\ref{thm:xstate} needs its tilts, as local filters were needed at $k=N-1$~\cite{GuhneSeevinck2010}. For permutation-invariant populations, such as those of the damped GHZ state, the exponential-cone program of Eq.~\eqref{eq:expcone} reduces to one constraint per Hamming weight (SM Sec.~\ref{sm:sym_x}, Corollary~2). At $N=100$ and $k=N/4$, the damped GHZ state keeps $D>k$ up to $\gamma=0.497$, whereas coverings without tilts certify it only up to $\gamma=0.350$ (SM Sec.~\ref{sm:damping}).

\textbf{Comparison with other criteria}---Under local depolarizing noise at $N=100$ [Fig.~\ref{fig:criteria}], the covering witness~\eqref{eq:witness}, with weights optimized for the noisy populations (SM Corollary~1), certifies $D\geq84$ at $q=0.1$, the exact depth, where the GHZ coherence is only $(1-q)^{100}/2\approx1.3\times10^{-5}$. At the same noise the uniform weights of Ref.~\cite{HongGaoYan2021} certify $D\geq7$, and QFI and fidelity certify nothing. In white noise the separation is even larger: certifying $D>25$ of $N=100$ qubits needs a GHZ weight of $0.5$ for fidelity, $0.25$ for QFI and $0.125$ for uniform weights, whereas $9.6\times10^{-8}$ suffices for the covering witness.

\textbf{Certified depth in experiments}---Our test needs only data that GHZ experiments already record: the Hamming-weight distribution $P_w$ of the $Z$-basis populations, and the amplitude $C=2|\rho(0^N,1^N)|$ of the parity oscillation~\cite{Sackett2000}. Averaging any measured state over qubit relabelings and local $Z$ rotations turns it into a permutation-invariant single-coherence X state with the same $P_w$, $C$ and $k$-producibility (SM Sec.~\ref{sm:sym_x}). By Theorem~\ref{thm:xstate}, the data $(P_w,C)$ are reproduced by a $k$-producible state iff there exist weights $C_\lambda\ge0$ and tilts $s_{\lambda,\ell}$, one per maximal shape $\lambda$ (multiset of block sizes, two smallest summing to more than $k$) and block size $\ell$, with
\begin{equation}
\sum_\lambda C_\lambda=\frac C2,\qquad\sum_\lambda C_\lambda\,\mu_\lambda(w)\le P_w\quad\text{for }w=0,\dots,N,
\label{eq:exp_program}
\end{equation}
where $\mu_\lambda(w)=\sum_{|z|=w}\mu_\pi(z)$ for any partition $\pi$ of shape $\lambda$ with tilt $s_{\lambda,\ell}$ on its blocks of size $\ell$ (SM Corollary~2). Depth $D>k$ is thus certified exactly when Eq.~\eqref{eq:exp_program} has no solution, i.e., when the largest $\sum_\lambda C_\lambda$ the constraints on $P_w$ allow falls below $C/2$. Solvers return, with that optimum, a multiplier $\lambda_w\ge0$ for each constraint on $P_w$; rescaled and checked against every shape (SM Eq.~\eqref{eq:sm_sym_dual}), they give a linear witness in the measured data: every $k$-producible state has $\sum_w\lambda_wP_w\ge C/2$, while the data give $\sum_w\lambda_wP_w<C/2$. With error bars, the same program runs on the whole confidence region (SM Sec.~\ref{sm:experiment}).

\begin{table}[t]
\caption{\textbf{Entanglement depth certified from raw public GHZ data.} Data sets that release the $Z$-basis histogram, at sizes with fidelity $F\le1/2$: IBM 100 qubits~\cite{BigCats2025}, and three IBM processors from the NQUIRE data release~\cite{NQUIREdata2026}, one size each, the one where the witness certifies most. Both columns give the depth certified at one-sided $3\sigma$ confidence from the same data, by the uniform cut weights of Ref.~\cite{HongGaoYan2021} and by Eq.~\eqref{eq:exp_program} (this work). Every run and size is in SM Table~\ref{tab:sm_experiment}.}
\label{tab:experiment}
\centering
\begin{tabular}{lcccc}
\hline\hline
Experiment & $N$ & $F$ & Uniform & This work \\
\hline
IBM (2025) & 100 & 0.07 & 17 & 29 \\
IBM Pittsburgh (2026) & 28 & 0.49 & 14 & 26 \\
IBM Torino (2026) & 23 & 0.32 & 12 & 16 \\
IBM Miami (2026) & 15 & 0.48 & 8 & 14 \\
\hline\hline
\end{tabular}

\end{table}

Table~\ref{tab:experiment} lists the public raw data that release $P_w$, at sizes with $F\le1/2$. I use raw counts, without readout mitigation or post-selection, because mitigation can itself create false positives~\cite{Guo2025}; raw counts certify the depth of the prepared state under a standard readout model (SM Sec.~\ref{sm:readout}). Whereas uniform weights read only $P_{\rm GHZ}=P_0+P_N$, Eq.~\eqref{eq:exp_program} uses every $P_w$ and certifies more in every row. On the released IBM 100-qubit data of Ref.~\cite{BigCats2025} [40\,000 shots, raw $F=0.067(1)$ from the counts], Eq.~\eqref{eq:exp_program} certifies $D\geq29$ at $3\sigma$ and $D\geq34$ at the point estimate, whereas uniform weights certify $D\geq17$ at $3\sigma$. On the NQUIRE release~\cite{NQUIREdata2026} (three further IBM processors, about 1200 shots per setting), it certifies more at 17 of the 19 sizes with $F\le1/2$. Where only $P_{\rm GHZ}$ and $C$ are tabulated, as for Rydberg atoms~\cite{Omran2019} and trapped ions~\cite{Monz2011}, the best test coincides with uniform weights and still certifies $D\geq10$ of 20 atoms at $F=0.40$ (SM Table~\ref{tab:sm_experiment}).

\textbf{Conclusion}---I have determined the exact entanglement-depth threshold of white-noise GHZ states for every $N$ and $k$ via a dual packing--covering linear program, proved its binary-entropy staircase at large $N$, and extended exactness to all single-coherence X states. The resulting dual witnesses require only $Z$-basis populations and parity oscillations and certify large depth in published GHZ-state experiments where fidelity certifies none. Two natural directions open from this work. First, local bit-flip or correlated noise produces general X states with multiple anti-diagonal coherences $\rho(z,\zb)$, where applying Theorem~\ref{thm:xstate} to a single coherence is necessary but not sufficient; extending the packing--covering duality to multiple coherences would capture general Pauli noise exactly. Second, the same strategy may yield exact or tight depth thresholds for other useful quantum states, such as graph and Dicke states. Finally, since the constraints of Theorem~\ref{thm:xstate} are convex, the trace or Hilbert--Schmidt distance of a single-coherence X state to the $k$-producible set is also a convex program.

\begin{acknowledgments}
The main theorem and its proof were developed in collaboration with Claude Opus~5.5 (Anthropic). L.L.\ acknowledges support from the University of Toronto Arts \& Science Postdoctoral Fellowship Program. The exact LPs were solved with SoPlex. Claude (Anthropic) was also used to assist with testing the research software, and both Claude (Anthropic) and Gemini (Google) were used to assist in polishing and improving the readability of the manuscript. The generated code was reviewed, tested, and validated by the author, who takes full responsibility for the software, analyses, integrity, and conclusions reported in this work.
\end{acknowledgments}

\begin{dataavailability}
The code that solves the linear programs, produces the exact certificates, and certifies depth from Hamming-weight data is available at \url{https://github.com/liukeLyu/ghz-entanglement-depth}. The experimental data analyzed here are those published in Refs.~\cite{Monz2011,Omran2019,BigCats2025,NQUIREdata2026}.
\end{dataavailability}

\bibliographystyle{apsrev4-2}
\bibliography{references}

\clearpage
\onecolumngrid
\begin{center}
\textbf{\large Supplemental Material for ``Exact Entanglement Depth of Noisy GHZ States''}
\end{center}

\setcounter{secnumdepth}{2}
\setcounter{section}{0}
\setcounter{equation}{0}
\setcounter{figure}{0}
\setcounter{table}{0}
\renewcommand{\thesection}{S\arabic{section}}
\renewcommand{\theequation}{S\arabic{equation}}
\renewcommand{\thefigure}{S\arabic{figure}}
\renewcommand{\thetable}{S\arabic{table}}
\renewcommand{\theHequation}{S\arabic{equation}}
\renewcommand{\theHtable}{S\arabic{table}}
\renewcommand{\theHfigure}{S\arabic{figure}}
\renewcommand{\theHsection}{S\arabic{section}}

\section{Proof of the threshold}
\label{sm:proof}

\paragraph{Definitions.} Strings $z\in\{0,1\}^N$ label the computational basis. A pure state $\psi$ is a product over a partition $\pi$ of the qubits if $\psi(z)=\prod_{B\in\pi}\phi_B(z_B)$ for all $z$, where $z_B$ is the restriction of $z$ to block $B$. A state is $k$-producible if it is a finite mixture of pure states, each a product over some partition whose blocks have at most $k$ qubits~\cite{SorensenMolmer2001,GuhneTothBriegel2005}; its depth is the smallest such $k$. Let $\mathcal A$ be the set of the $2^{N-1}-1$ nontrivial unordered cuts $\{A,A^c\}$, and $\mathcal P_k$ the set of partitions into at least two blocks of at most $k$ qubits (``allowed''). A cut belongs to $\pi$, written $A\in\pi$, if $A$ is a union of blocks of $\pi$; then so is $A^c$, so the definition does not depend on which side is called $A$. For a cut, $z_A$ is 0 on $A$ and 1 on $A^c$, and $\zb_A$ is its bit flip; the pair $\{z_A,\zb_A\}$ depends only on the cut. I write $\sigma(z)=\bra z\sigma\ket z$ and $\sigma(z,z')=\bra z\sigma\ket{z'}$.

\paragraph{The linear programs.} With the $|\mathcal A|\times|\mathcal P_k|$ incidence matrix $M_k$, with $(M_k)_{A\pi}=1$ if $A\in\pi$ and 0 otherwise, define
\begin{equation}
Y_{\rm pack}=\max\big\{\mathbf 1^\top\beta:\ \beta\geq0,\ M_k\beta\le\mathbf 1\big\},\qquad
Y_{\rm cov}=\min\big\{\mathbf 1^\top y:\ y\geq0,\ M_k^\top y\geq\mathbf 1\big\},
\label{eq:sm_lp}
\end{equation}
I call a feasible $\beta$ in Eq.~\eqref{eq:sm_lp} a \emph{$k$-packing} and a feasible $y$ a \emph{$k$-covering} (or just packing and covering when $k$ is fixed). Both LPs are feasible: $\beta=0$ is a packing, and $y=\mathbf 1$ is a covering, since every $k$-partition contains a cut (any single block). By strong duality~\cite[Sec.~5.2.3 and Ex.~5.23]{BoydVandenberghe2004} both optima are attained and $Y_{\rm pack}=Y_{\rm cov}=:Y^*$.

\subsection{Two tools}

For a partition $\pi$ into $m_\pi$ blocks $B$, a string is \emph{block-constant} if it takes one value on each block; the $2^{m_\pi}$ such strings form $\mathcal C_\pi$ (e.g., $\{0000,0011,1100,1111\}$ for $\pi=\{12\}\{34\}$), and $\bar u$ is the bit flip of $u$. The strings of $\mathcal C_\pi$ other than $0^N,1^N$ are exactly the $z_A,\zb_A$ with $A\in\pi$ (take $A$ to be the union of the blocks where the string is 0).

\textbf{Lemma 1 (products on block-constant strings).} If $\psi$ is a product over $\pi$, then for every $u\in\mathcal C_\pi$
\begin{equation}
\psi(u)\,\psi(\bar u)=\psi(0^N)\,\psi(1^N).
\label{eq:sm_block}
\end{equation}
In particular $\psi(z_A)\psi(\zb_A)=\psi(0^N)\psi(1^N)$ for every cut $A\in\pi$.

\emph{Proof.} On each block, one of $u,\bar u$ is all-0 and the other all-1, so both sides are products of the same block amplitudes. $\square$

\textbf{Lemma 2 (twirl).} For $\theta\in(\mathbb Z_4)^N$ with $\sum_j\theta_j\equiv0\pmod 4$, let $U_\theta=\bigotimes_{j=1}^N\mathrm{diag}(1,i^{\theta_j})$, and let $\mathcal T(\sigma)$ be the average of $U_\theta\sigma U_\theta^\dagger$ over these $4^{N-1}$ choices (the phase step of the depolarization in Ref.~\cite[Sec.~IV\,B]{DurCirac2000}, with phases in $\mathbb Z_4$). For every $\sigma$,
\begin{equation}
\mathcal T(\sigma)=\sum_z\sigma(z)\ketbra zz+\sigma(0^N,1^N)\ketbra{0^N}{1^N}+\sigma(1^N,0^N)\ketbra{1^N}{0^N}.
\label{eq:sm_twirl}
\end{equation}
Each $U_\theta$ is a product of one-qubit unitaries, so $\mathcal T$ maps a product over $\pi$ to a mixture of products over $\pi$.

\emph{Proof.} $U_\theta\ketbra uvU_\theta^\dagger=i^{\sum_j\theta_jd_j}\ketbra uv$ with $d_j=u_j-v_j\in\{-1,0,1\}$. Substituting $\theta_N=-\sum_{j<N}\theta_j$, the exponent is $\sum_{j<N}\theta_j(d_j-d_N)$, and averaging each free $\theta_j$ over $\mathbb Z_4$ gives 1 if $d_j\equiv d_N\pmod 4$ for every $j<N$, and 0 otherwise. As $|d_j-d_N|\le2$, the entry survives iff all $d_j$ are equal: all 0 ($u=v$), all $1$ ($u=1^N$, $v=0^N$) or all $-1$. $\square$

\subsection{Lower half: the witness}

\textbf{Lemma 3 (witnesses).} Let $y$ be a $k$-covering. Every $k$-producible $\sigma$ satisfies
\begin{equation}
|\sigma(0^N,1^N)|\le\sum_Ay_A\sqrt{\sigma(z_A)\sigma(\zb_A)},\qquad\text{hence}\qquad2\,\mathrm{Re}\,\sigma(0^N,1^N)\le\sum_Ay_A\big[\sigma(z_A)+\sigma(\zb_A)\big],
\label{eq:sm_witness}
\end{equation}
i.e., $\Tr(W_y\sigma)\geq0$.

\emph{Proof.} For a product $\psi$ over $\pi\in\mathcal P_k$ (so its blocks have at most $k$ qubits), the covering condition $(M_k^\top y)_\pi=\sum_{A\in\pi}y_A\geq1$ and Lemma~1 give
\begin{equation*}
|\psi(0^N)\psi(1^N)|\le\sum_{A\in\pi}y_A|\psi(0^N)\psi(1^N)|=\sum_{A\in\pi}y_A|\psi(z_A)||\psi(\zb_A)|\le\sum_Ay_A|\psi(z_A)||\psi(\zb_A)|.
\end{equation*}
A $k$-producible $\sigma$ is a mixture $\sum_jp_j\ketbra{\psi_j}{\psi_j}$ with each $\psi_j$ a product over some allowed $\pi_j$. Then $|\sigma(0^N,1^N)|\le\sum_jp_j|\psi_j(0^N)\psi_j(1^N)|$ (triangle inequality), the bound above for each $\psi_j$, and the Cauchy--Schwarz inequality $\sum_jp_j|\psi_j(z_A)||\psi_j(\zb_A)|\le\sqrt{\sigma(z_A)\sigma(\zb_A)}$ give the first inequality; $\mathrm{Re}\,\sigma(0^N,1^N)\le|\sigma(0^N,1^N)|$ and $2\sqrt{ab}\le a+b$ give the second. $\square$

For the white noise GHZ state $\rho(x)$, $\rho(0^N,1^N)=x/2$ and $\rho(z_A)=\rho(\zb_A)=(1-x)/2^N$ (as $z_A,\zb_A\notin\{0^N,1^N\}$), so $\Tr(W_y\rho)=2Y(1-x)/2^N-x$ with $Y=\sum_Ay_A$. This is negative iff $x>2Y/(2^N+2Y)$.

Uniform weights $y_A=1/(2^{m-1}-1)$, $m=\lceil N/k\rceil$, form a covering, since every allowed partition has at least $m$ blocks and so at least $2^{m-1}-1$ cuts; with them, Lemma~3 is Theorem~1 of Ref.~\cite{HongGaoYan2021} for the GHZ coherence. At $k=N-1$ ($m=2$) these weights are $y=\mathbf 1$, and Lemma~3 is the biseparability criterion of G\"uhne and Seevinck~\cite{GuhneSeevinck2010}.

\subsection{Upper half: the decomposition}

\textbf{Lemma 4 (decomposition).} If $\beta$ is a $k$-packing and $0\le x<1$ with $2^{N-1}x/(1-x)\le\mathbf 1^\top\beta$, then $\rho(x)$ is $k$-producible.

\emph{Proof.} For an allowed $\pi$, the product $\phi_\pi=\bigotimes_B(\ket{0_B}+\ket{1_B})/\sqrt2$ has amplitude $2^{-m_\pi/2}$ on every string of $\mathcal C_\pi$ and none elsewhere, so by Lemma~2
\begin{equation}
\tau_\pi:=\mathcal T\big(\ketbra{\phi_\pi}{\phi_\pi}\big)=2^{-m_\pi}\Big[\sum_{u\in\mathcal C_\pi}\ketbra uu+\ketbra{0^N}{1^N}+\ketbra{1^N}{0^N}\Big]
\label{eq:sm_tau}
\end{equation}
is a mixture of products over $\pi$. Scaling $\beta$ down keeps it a packing, so assume $\mathbf 1^\top\beta=2^{N-1}x/(1-x)$, and set $q_\pi=(1-x)2^{m_\pi-N}\beta_\pi$. By Eq.~\eqref{eq:sm_tau}, $q_\pi\tau_\pi$ puts $(1-x)2^{-N}\beta_\pi$ on the GHZ coherence and on each string of $\mathcal C_\pi$, so $\sum_\pi q_\pi\tau_\pi$ has coherence $x/2$, population $x/2$ on each of $0^N$ and $1^N$ (in every $\mathcal C_\pi$), population $(1-x)2^{-N}(M_k\beta)_A$ on each of $z_A$ and $\zb_A$, and no other entries. Hence $\Delta=\rho(x)-\sum_\pi q_\pi\tau_\pi$ is diagonal, with $\Delta(z_A)=\Delta(\zb_A)=(1-x)2^{-N}[1-(M_k\beta)_A]\geq0$ and $\Delta(0^N)=\Delta(1^N)=(1-x)/2^N$. A nonnegative diagonal matrix is a nonnegative combination of basis states, which are products over the partition into single qubits. So $\rho(x)=\sum_\pi q_\pi\tau_\pi+\sum_z\Delta(z)\ketbra zz$ is a mixture of $k$-producible states. $\square$

\subsection{The theorem}

\textbf{Theorem~\ref{thm:threshold} (restated).} For $N\geq2$, $1\le k<N$ and $0\le x\le1$, $\rho(x)$ is $k$-producible iff $x\le x^*_k(N)=2Y^*/(2^N+2Y^*)$.

\emph{Proof.} Since $Y^*<\infty$, $x^*<1$. If $x\le x^*$, then $2^{N-1}x/(1-x)\le Y^*$, and an optimal packing gives the decomposition of Lemma~4. If $x>x^*$, an optimal covering $y$, with $\sum_Ay_A=Y^*$, gives $\Tr(W_y\rho)=2Y^*(1-x)/2^N-x<0$, so $\rho(x)$ is not $k$-producible by Lemma~3. $\square$

\section{Reduction to cut sizes and partition shapes}
\label{sm:sym}

\paragraph{Symmetric LP.} Relabelling the qubits by a permutation $g$ permutes the cuts and the allowed partitions and leaves $M_k$ unchanged: $(M_k)_{gA,\,g\pi}=(M_k)_{A\pi}$. So if $y$ is a covering, so is $y\circ g$, with the same value, and the average of $y\circ g$ over all $g$ is a covering of the same value that depends only on the cut size $s=\min(|A|,N-|A|)$; write $\bar y_s$ for its value on the cuts of size $s$. Let $\nu$ be the vector whose entry $\nu_s$ is the number of cuts of size $s$: $\binom Ns$ for $s<N/2$, and $\frac12\binom Ns$ at $s=N/2$, where both sides of a cut have size $s$. Let $\bar M_k$ be the reduced incidence matrix, whose entry $n_\lambda(s)$ is the number of cuts of size $s$ that belong to one partition of shape $\lambda$ (its multiset of block sizes). Such a cut is a union of blocks with $s$ qubits, so $n_\lambda(s)$ is the coefficient of $t^s$ in $\prod_i(1+t^{\lambda_i})$ for $s<N/2$, and half of it at $s=N/2$. Then $(M_k^\top y)_\pi=(\bar M_k^\top\bar y)_\lambda$ for $\pi$ of shape $\lambda$, and $\mathbf 1^\top y=\nu^\top\bar y$, so, with the second equality by LP duality,
\begin{equation}
Y^*=\min\big\{\nu^\top\bar y:\ \bar y\geq0,\ \bar M_k^\top\bar y\geq\mathbf 1\big\}=\max\big\{\mathbf 1^\top\bar\beta:\ \bar\beta\geq0,\ \bar M_k\bar\beta\le\nu\big\},
\label{eq:sm_sym}
\end{equation}
where $\bar y=(\bar y_s)$ has one entry per cut size $s=1,\dots,\lfloor N/2\rfloor$, $\bar\beta=(\bar\beta_\lambda)$ has one entry per shape $\lambda$ (an integer partition of $N$ into at least two parts, all $\le k$), and $\bar M_k$ has rows $s$ and columns $\lambda$. For example, at $N=4$, $k=2$ [Eq.~\eqref{eq:M42}], rows $s=1,2$ and columns $\lambda=2{+}2,\,2{+}1{+}1,\,1^4$ give
\begin{equation*}
\bar M_2=\begin{pmatrix}0&2&4\\1&1&3\end{pmatrix},\qquad \nu=\begin{pmatrix}4\\3\end{pmatrix},
\end{equation*}
and $\bar y=(0,1)^\top$ and $\bar\beta=(3,0,0)^\top$ both have value $Y^*(4,2)=3$.

\paragraph{Exact values.} A shape is maximal if its two smallest blocks sum to more than $k$; a covering of every maximal shape covers every shape, since refining a partition only adds cuts. I solve Eq.~\eqref{eq:sm_sym} by cutting planes: an exact rational LP (SoPlex~8.1~\cite{SCIP10} in exact mode~\cite{Gleixner2016,GleixnerSteffy2020}) over a small set of active shapes, separated over all maximal shapes until every one is covered, and check the result in exact arithmetic: a rational $\bar y\geq0$ that covers every shape and a rational $\bar\beta\geq0$ that satisfies every size constraint, with equal objectives. By weak duality this certifies $Y^*$. I did so for every $k$ at every $N\le62$ (the thresholds of Fig.~\ref{fig:main}) and at $N=100$, 200 and 300 (slowest $k$: 0.1, 3 and 137\,s).

\section{The law and its bounds}
\label{sm:law}

Throughout, $m=\lceil N/k\rceil$ is the fewest blocks an allowed partition can have, $g=\lfloor N/m\rfloor$, and $\lambda^*$ is the balanced shape: $N=mg+r$ with $0\le r<m$, split into $r$ blocks of $g+1$ qubits and $m-r\geq1$ blocks of $g$ qubits (e.g., $N=7$, $k=3$ gives $m=3$, $g=2$, $r=1$ and $\lambda^*=(3,2,2)$). Its largest block has $\lceil N/m\rceil\le k$ qubits, so $\lambda^*$ is allowed when $m\geq2$.

\textbf{Lemma 5 (small-cut covering).} Weight $\bar y_s=1$ on the cuts of size $s\le g$, and 0 on the others, is a covering, so $Y^*\le\sum_{s\le g}\nu_s\le\sum_{s=1}^g\binom Ns$. \emph{Proof.} An allowed partition has at least $m$ blocks, so its smallest block has at most $g$ qubits (as $N/m<g+1$); the cut splitting it off has $\bar y_s=1$. $\square$

\textbf{Lemma 6 (balanced packing).} Let $m\geq2$. $\bar\beta_{\lambda^*}=\binom Ng/2^m$, and $\bar\beta_\lambda=0$ for $\lambda\neq\lambda^*$, is feasible for the maximum in Eq.~\eqref{eq:sm_sym}, so $Y^*\geq\binom Ng/2^m$.

\emph{Proof.} Feasibility means $\bar\beta_{\lambda^*}n_{\lambda^*}(s)\le\nu_s$ for every cut size $s$. For $s<N/2$, $n_{\lambda^*}(s)$ is the coefficient of $t^s$ in $(1+t^{g+1})^r(1+t^g)^{m-r}$ (Sec.~\ref{sm:sym}). For $0<s<g$ this coefficient is 0. For $g\le s<N/2$ it is at most $2^m$, the sum of all coefficients, and $\binom Ns\geq\binom Ng$, so $\bar\beta_{\lambda^*}n_{\lambda^*}(s)\le\binom Ng\le\nu_s$. At $s=N/2$ both sides are halved, and the same bound holds. $\square$

\paragraph{The exponent.} Let $k<N/2$, so $m\geq3$ and $q=g/N\le1/2$, and let $H(q)=-q\log_2q-(1-q)\log_2(1-q)$ be the binary entropy. By Lemmas~5 and~6, $\binom Ng/2^m\le Y^*\le\sum_{s\le g}\binom Ns$. Here $\binom Ng\geq2^{NH(q)}/(N+1)$ (in $1=\sum_{j=0}^N\binom Nj q^j(1-q)^{N-j}$, the largest of the $N+1$ terms is $j=g=qN$, so $\binom Ng 2^{-NH(q)}=\binom Ng q^g(1-q)^{N-g}\ge1/(N+1)$), and $\sum_{s\le g}\binom Ns\le2^{NH(q)}$~\cite[Theorem~3.1]{Galvin2014}. Hence $\log_2Y^*=NH(q)+O(m+\log N)$, and since $x^*=2Y^*/(2^N+2Y^*)$ with $Y^*\le2^{N-1}$, $\log_2x^*_k(N)=-N[1-H(q)]+O(m+\log N)$. For $k=\lfloor\alpha N\rfloor$ with fixed $\alpha<1/2$ and $1/\alpha\notin\mathbb Z$, $m\to\lceil1/\alpha\rceil$ and $q\to1/m$, which gives the limit behind Eq.~\eqref{eq:law}; at fixed $m$ the plateau edges $u^*_k=-\frac1N\log_2x^*_k$ differ from $1-H(q)$ by $O(\log N/N)$.

\section{Single-coherence X states and symmetric witnesses}
\label{sm:xstate}

\subsection{General criterion}

\paragraph{Setting.} A single-coherence X state $\rho$, Eq.~\eqref{eq:scx}, has diagonal populations $p(z)=\rho(z,z)$ and a single off-diagonal coherence $c=\rho(0^N,1^N)$ (with its conjugate), whereas a general X state may also carry the other anti-diagonal entries $\rho(z,\zb)$. As in Sec.~\ref{sm:proof}, $\mathcal C_\pi$ is the set of strings block-constant on $\pi$: it contains $0^N$, $1^N$, and the cut strings $z_A$ and $\zb_A$ with $A\in\pi$. For $u\in\mathcal C_\pi$, the sign vector $t_\pi(u)\in\{\pm1\}^{m_\pi}$ is $+1$ on blocks where $u$ is 0 and $-1$ where it is 1 (e.g., $t_\pi(0011)=(+1,-1)$ for $\pi=\{12\}\{34\}$). A tilt is a vector $s\in\mathbb R^{m_\pi}$, with $s\cdot t=\sum_Bs_Bt_B$.

\textbf{Theorem~\ref{thm:xstate} (single-coherence X states; restated).} Let $N\geq2$, $1\le k<N$, and let $\rho$ be a single-coherence X state. Then $\rho$ is $k$-producible iff the following program has a solution:
\begin{equation}
\begin{aligned}
\text{find}\quad&c_\pi\ge0\text{ and }s_\pi\in\mathbb R^{m_\pi}\text{ for every }\pi\in\mathcal P_k\\
\text{s.t.}\quad&\textstyle\sum_\pi c_\pi=|c|,\\
&\textstyle\sum_\pi c_\pi\,\mu_\pi(z)\le p(z)\quad\text{for every }z\in\{0,1\}^N,
\end{aligned}
\label{eq:sm_expcone}
\end{equation}
with $\mu_\pi(z)=e^{s_\pi\cdot t_\pi(z)}$ for $z\in\mathcal C_\pi$ and 0 otherwise.

\emph{Proof, ``only if''.} Assume $\rho$ is $k$-producible. For a pure product $\psi=\bigotimes_{B\in\pi}\psi_B$ over $\pi\in\mathcal P_k$, write $a_B=\langle0_B|\psi_B\rangle$ and $b_B=\langle1_B|\psi_B\rangle$ for the all-0 and all-1 amplitudes on block $B$. Then $\kappa:=|\psi(0^N)\psi(1^N)|=\prod_B|a_Bb_B|$. When $\kappa>0$, set $s_B=\log|a_B/b_B|$, so that $|a_B|^2=|a_Bb_B|e^{s_B}$ and $|b_B|^2=|a_Bb_B|e^{-s_B}$. Multiplying over blocks gives, for every $u\in\mathcal C_\pi$,
\begin{equation}
|\psi(u)|^2=\kappa\,e^{s\cdot t_\pi(u)}.
\label{eq:sm_core}
\end{equation}
Now write $\rho=\sum_jw_j\ketbra{\psi_j}{\psi_j}$, with each $\psi_j$ a product over some $\pi_j\in\mathcal P_k$. Restricting all sums over $j$ below to terms with $\kappa_j>0$, group them by partition: set $c_\pi=\sum_{j:\pi_j=\pi}w_j\kappa_j$ and take the weighted average tilt $s_\pi=\sum_{j:\pi_j=\pi}w_j\kappa_js_j/c_\pi$ (arbitrary if $c_\pi=0$). By the convexity of the exponential (Jensen's inequality) and Eq.~\eqref{eq:sm_core}, for every $z\in\mathcal C_\pi$,
\begin{equation*}
c_\pi e^{s_\pi\cdot t_\pi(z)}\le\sum_{j:\pi_j=\pi}w_j\kappa_je^{s_j\cdot t_\pi(z)}=\sum_{j:\pi_j=\pi}w_j|\psi_j(z)|^2.
\end{equation*}
Summing over $\pi$ with $z\in\mathcal C_\pi$ gives $\sum_\pi c_\pi\mu_\pi(z)\le\sum_jw_j|\psi_j(z)|^2\le p(z)$. By the triangle inequality, $\sum_\pi c_\pi=\sum_jw_j\kappa_j\ge|c|$. Rescaling every $c_\pi$ by $|c|/\sum_\pi c_\pi\le1$ (or setting $c_\pi=0$ if $c=0$) keeps all population bounds and makes $\sum_\pi c_\pi=|c|$, solving Eq.~\eqref{eq:sm_expcone}. $\square$

\emph{Proof, ``if''.} Given a solution $(c_\pi,s_\pi)$ of Eq.~\eqref{eq:sm_expcone}, I build a $k$-producible decomposition of $\rho$. If $c=0$, $\rho$ is diagonal and hence 1-producible. Otherwise, the one-qubit unitary $\mathrm{diag}(1,e^{i\arg c})$ maps $c$ to $|c|$, leaves all populations unchanged, and preserves $k$-producibility, so I may assume $c>0$. For each $\pi$, define $\phi_\pi=\bigotimes_B(\alpha_B\ket{0_B}+\beta_B\ket{1_B})$ with $\alpha_B,\beta_B>0$, $\alpha_B^2+\beta_B^2=1$ and $\alpha_B/\beta_B=e^{s_{\pi,B}}$. By Lemma~2 and Eq.~\eqref{eq:sm_core},
\begin{equation}
\tau_\pi:=\mathcal T\big(\ketbra{\phi_\pi}{\phi_\pi}\big)=\kappa_\pi\Big[\sum_{u\in\mathcal C_\pi}e^{s_\pi\cdot t_\pi(u)}\ketbra uu+\ketbra{0^N}{1^N}+\ketbra{1^N}{0^N}\Big],\qquad\kappa_\pi=\prod_B\alpha_B\beta_B>0,
\label{eq:sm_tau_tilt}
\end{equation}
is a mixture of products over $\pi$. Set $\sigma=\sum_\pi(c_\pi/\kappa_\pi)\tau_\pi$ and $\Delta=\rho-\sigma$. By Eq.~\eqref{eq:sm_tau_tilt}, $\sigma(0^N,1^N)=\sum_\pi c_\pi=c$, $\sigma$ has no other off-diagonal entries, and $\sigma(z)$ is the left-hand side of Eq.~\eqref{eq:sm_expcone}. Thus $\Delta$ is diagonal and nonnegative, so $\rho=\sigma+\sum_z\Delta(z)\ketbra zz$ is a mixture of $k$-producible states. $\square$

\paragraph{Exponential-cone form.} In the variables $(c_\pi,u_\pi=c_\pi s_\pi)$, each term of Eq.~\eqref{eq:sm_expcone} is $c_\pi e^{u_\pi\cdot t_\pi(z)/c_\pi}$, and the points $(c,v,w)$ with $c>0$ and $c\,e^{v/c}\le w$ form the exponential cone. Equation~\eqref{eq:sm_expcone} is therefore a convex feasibility problem, which standard conic solvers decide globally up to numerical tolerance.

\paragraph{Maximal partitions.} Both sums in Eq.~\eqref{eq:sm_expcone} may be restricted to maximal partitions, those in which no two blocks can be merged within size $k$ (equivalently, the two smallest blocks sum to more than $k$). Indeed, any pure product over $\pi\in\mathcal P_k$ is also a product over any coarser partition $\pi'\in\mathcal P_k$ obtained by merging blocks of $\pi$, simply by grouping the merged blocks' states together. Repeating until no merge stays within size $k$ expresses every $k$-producible state as a mixture of products over maximal partitions (each still has at least two blocks since $k<N$). Applying the ``only if'' proof above to that decomposition yields a solution of Eq.~\eqref{eq:sm_expcone} supported solely on maximal partitions.

\paragraph{Dual witnesses.} The dual problem gives linear witnesses:
\begin{equation}
\begin{aligned}
\text{find}\quad&\lambda\\
\text{s.t.}\quad&\lambda(z)\ge0\quad\text{for every }z,\\
&\textstyle\sum_z\lambda(z)\,\mu_\pi(z)\ge1\quad\text{for every }\pi\in\mathcal P_k\text{ and every tilt }s_\pi\in\mathbb R^{m_\pi},\\
&\textstyle\sum_z\lambda(z)\,p(z)<|c|.
\end{aligned}
\label{eq:sm_dual}
\end{equation}
Any solution $\lambda$ certifies that $\rho$ is not $k$-producible: if Eq.~\eqref{eq:sm_expcone} had a solution $(c_\pi,s_\pi)$, then
\begin{equation*}
|c|=\sum_\pi c_\pi\le\sum_\pi c_\pi\sum_z\lambda(z)\mu_\pi(z)=\sum_z\lambda(z)\sum_\pi c_\pi\mu_\pi(z)\le\sum_z\lambda(z)p(z),
\end{equation*}
contradicting the last inequality. Setting $\lambda(z_A)=\lambda(\zb_A)=y_A/2$ and $\lambda(0^N)=\lambda(1^N)=0$ recovers the linear witness of Lemma~3: since $t_\pi(\zb_A)=-t_\pi(z_A)$ and $e^a+e^{-a}\ge2$, the second constraint reduces to the covering condition $\sum_{A\in\pi}y_A\ge1$, and $|c|\le\sum_z\lambda(z)p(z)$ becomes $2|c|\le\sum_A y_A[p(z_A)+p(\zb_A)]$. The second constraint is an infinite family, one inequality for every tilt $s_\pi\in\mathbb R^{m_\pi}$, so a solution cannot be checked tilt by tilt. It reduces to one finite check per partition. Its left side is a positive sum of exponentials, $f_\pi(s_\pi)=\sum_{z\in\mathcal C_\pi}\lambda(z)e^{s_\pi\cdot t_\pi(z)}$, so the constraint says $\inf_{s_\pi}f_\pi\ge1$. Choose weights $q(z)\ge0$ on $\mathcal C_\pi$ with $\sum_zq(z)=1$ and $\sum_zq(z)\,t_\pi(z)=0$. Weighted AM--GM gives, for every $s_\pi$,
\begin{equation*}
f_\pi(s_\pi)=\sum_zq(z)\frac{\lambda(z)}{q(z)}e^{s_\pi\cdot t_\pi(z)}\ge\prod_z\Big[\frac{\lambda(z)}{q(z)}\Big]^{q(z)}e^{s_\pi\cdot\sum_zq(z)t_\pi(z)}=\prod_z\Big[\frac{\lambda(z)}{q(z)}\Big]^{q(z)},
\end{equation*}
where terms with $q(z)=0$ are omitted and the tilt drops out because $\sum_zq(z)t_\pi(z)=0$. So one $q$ whose product is at least 1 proves the constraint for all tilts at once, and by convex duality applied to $\log f_\pi$ [Ref.~\cite{BoydVandenberghe2004}, Sec.~5.7.1, Eq.~(5.62)] such a $q$ exists whenever $\inf_{s_\pi}f_\pi\ge1$. A solution of Eq.~\eqref{eq:sm_dual} is thus certified by one weight vector $q$ per partition.

\paragraph{Known special cases.} The cases $k=1$ and $k=N-1$ were known for general X states. At $k=1$, Theorem~\ref{thm:xstate} reduces to the single-coherence case of the separability criterion of Ha, Han and Kye~[Ref.~\cite{HaHanKye2019}, Thm.~4.4]. At $k=N-1$ it is equivalent to the single-coherence case of the biseparability formula of Hashemi Rafsanjani et al.~\cite{HashemiRafsanjani2012}, Eq.~(5). For amplitude damping at $k=N-1$, G\"uhne and Seevinck found the exact threshold $\gamma<(2^{N-1}-1)^{-2/N}$ with local filters that act as the tilts~[Ref.~\cite{GuhneSeevinck2010}, Sec.~V].

\subsection{Flip-symmetric states}
\label{sm:flip}

\textbf{Corollary 1 (flip-symmetric single-coherence X states).} Let $N\geq2$, $1\le k<N$, and let $\rho$ be a single-coherence X state with $p(z)=p(\zb)$ for every $z$ (including $p(0^N)=p(1^N)$). Then $\rho$ is $k$-producible iff
\begin{equation}
|c|\le L_k:=\min\big\{p_{\mathcal A}^\top y:\ y\geq0,\ M_k^\top y\geq\mathbf 1\big\},
\label{eq:sm_cor1}
\end{equation}
where $p_{\mathcal A}=(p(z_A))_{A\in\mathcal A}$.

\emph{Proof.} ``Only if'': under $p(z_A)=p(\zb_A)$, the first inequality of Lemma~3 gives $|c|\le p_{\mathcal A}^\top y$ for every $k$-covering $y$, hence $|c|\le L_k$. ``If'': setting all tilts to zero and $\beta_\pi=c_\pi$, Eq.~\eqref{eq:sm_expcone} reduces to $\mathbf 1^\top\beta=|c|$, $M_k\beta\le p_{\mathcal A}$ (identical at $z_A$ and $\zb_A$), and $|c|\le p(0^N)=p(1^N)$ at $0^N$ and $1^N$. The last holds automatically, since positivity of the $2\times2$ block on $\{0^N,1^N\}$ gives $|c|^2\le p(0^N)p(1^N)=p(0^N)^2$. Both the covering LP ($y=\mathbf 1$) and its dual ($\beta=0$) are feasible, so strong duality gives $L_k=\max\{\mathbf 1^\top\beta:\ \beta\geq0,\ M_k\beta\le p_{\mathcal A}\}$. If $L_k=0$, then $c=0$ and $\rho$ is diagonal, hence 1-producible; otherwise an optimal $\beta$ rescaled by $|c|/L_k\le1$ solves Eq.~\eqref{eq:sm_expcone}, and Theorem~\ref{thm:xstate} applies. $\square$

For white noise, $p(z_A)=(1-x)/2^N$, $|c|=x/2$ and $L_k=Y^*(1-x)/2^N$, so Corollary~1 gives Eq.~\eqref{eq:threshold}.

\paragraph{Which noise gives such states.} Let each qubit $i$ undergo a channel $\mathcal E_i$ that is unital ($\mathcal E_i(I)=I$) and phase covariant ($\mathcal E_i(U_\phi\rho U_\phi^\dagger)=U_\phi\mathcal E_i(\rho)U_\phi^\dagger$ for every $Z$ rotation $U_\phi=\mathrm{diag}(1,e^{i\phi})$). On a single qubit, phase covariance forbids mixing different phase sectors, so $\mathcal E_i(\ketbra01)=\lambda_i\ketbra01$ and diagonal states stay diagonal; unitality then forces equal $0\to1$ and $1\to0$ flip rates, giving $\mathcal E_i(\ketbra00)=(1-e_i)\ketbra00+e_i\ketbra11$ and $\mathcal E_i(\ketbra11)=e_i\ketbra00+(1-e_i)\ketbra11$. Applying such unital, phase-covariant $\mathcal E_i$ to the four terms of $\ketbra{\GHZ}{\GHZ}=\frac12(\ketbra{0^N}{0^N}+\ketbra{1^N}{1^N}+\ketbra{0^N}{1^N}+\ketbra{1^N}{0^N})$ gives, with $f_i(0)=1-e_i$ and $f_i(1)=e_i$,
\begin{equation*}
\bigotimes_i\mathcal E_i\big(\ketbra{\GHZ}{\GHZ}\big)=\frac12\sum_z\Big[\prod_if_i(z_i)+\prod_if_i(1-z_i)\Big]\ketbra zz+\frac12\Big(\prod_i\lambda_i\ketbra{0^N}{1^N}+\prod_i\lambda_i^*\ketbra{1^N}{0^N}\Big),
\end{equation*}
a single-coherence X state with $p(z)=p(\zb)$, since $z\to\zb$ swaps the two products. Corollary~1 applies. For example, local depolarizing noise $\rho\to(1-q)\rho+q\Tr(\rho)\,I/2$ has $e=q/2$ and $\lambda=1-q$, while local dephasing $\rho\to(1-r)\rho+rZ\rho Z$ has $e=0$ and $\lambda=1-2r$. Compositions of such channels, global white noise and convex mixtures keep this form and this symmetry.

\subsection{Permutation-invariant states and the \texorpdfstring{$(P_w,C)$}{(P\_w, C)} witness}
\label{sm:sym_x}

When $p(z)$ depends only on the Hamming weight $w=|z|$, as for identical local noise or after qubit symmetrization, Eq.~\eqref{eq:sm_expcone} shrinks to a program over maximal shapes $\lambda$ (Sec.~\ref{sm:sym}) and weights $w=0,\dots,N$.

\textbf{Corollary 2 (permutation-invariant single-coherence X states).} Let $\rho$ be a single-coherence X state whose populations depend only on the Hamming weight, with total weight-$w$ population $P_w=\binom Nw p(z)$ ($|z|=w$). Then $\rho$ is $k$-producible iff the following program over the maximal shapes $\lambda$ has a solution:
\begin{equation}
\begin{aligned}
\text{find}\quad&C_\lambda\ge0\text{ and }s_{\lambda,\ell}\in\mathbb R\text{ for every }\lambda\text{ and block size }\ell\\
\text{s.t.}\quad&\textstyle\sum_\lambda C_\lambda=|c|,\\
&\textstyle\sum_\lambda C_\lambda\,\mu_\lambda(w)\le P_w\quad\text{for }w=0,\dots,N,
\end{aligned}
\label{eq:sm_sym_x}
\end{equation}
where, for a shape $\lambda$ with $n_\ell$ blocks of size $\ell$,
\begin{equation*}
\begin{aligned}
\mu_\lambda(w)&=\sum_{|z|=w}\mu_\pi(z)\\
&=\sum_{j:\,w(j)=w}a_j\,e^{\sum_\ell s_{\lambda,\ell}(n_\ell-2j_\ell)},\qquad a_j=\prod_\ell\binom{n_\ell}{j_\ell},\qquad w(j)=\sum_\ell\ell j_\ell.
\end{aligned}
\end{equation*}
In the first line, $\pi$ is any partition of shape $\lambda$ with tilt $s_{\lambda,\ell}$ on each block of size $\ell$; every such $\pi$ gives the same sum, since a qubit permutation maps one to another and preserves weights. In the second, $j=(j_\ell)$ runs over $0\le j_\ell\le n_\ell$.

\emph{Proof.} By Theorem~\ref{thm:xstate} and the maximal-partitions remark, $\rho$ is $k$-producible iff Eq.~\eqref{eq:sm_expcone} has a solution on maximal partitions. We show that it has one iff Eq.~\eqref{eq:sm_sym_x} has one.

Call $(c_\pi,s_\pi)$ symmetric if $c_\pi=C_\lambda/O_\lambda$ for every $\pi$ of shape $\lambda$ and every block of size $\ell$ carries tilt $s_{\lambda,\ell}$. Symmetric assignments and pairs $(C_\lambda,s_{\lambda,\ell})$ correspond one to one, with $\sum_\pi c_\pi=\sum_\lambda O_\lambda(C_\lambda/O_\lambda)=\sum_\lambda C_\lambda$. For a symmetric assignment, the left side $F(z)=\sum_\pi c_\pi\mu_\pi(z)$ of Eq.~\eqref{eq:sm_expcone} depends only on $|z|$, because a permutation $g$ maps $z$ to $gz$ and each $\pi$ to $g\pi$, which carries the same weight and tilts. Summing over the strings of weight $w$ and using the definition of $\mu_\lambda(w)$,
\begin{equation}
\sum_{|z|=w}F(z)=\sum_\lambda\frac{C_\lambda}{O_\lambda}\sum_{\pi\text{ of shape }\lambda}\ \sum_{|z|=w}\mu_\pi(z)=\sum_\lambda C_\lambda\,\mu_\lambda(w).
\label{eq:sm_Fsum}
\end{equation}

\emph{From Eq.~\eqref{eq:sm_expcone} to Eq.~\eqref{eq:sm_sym_x}.} Let $(c_\pi,s_\pi)$ solve Eq.~\eqref{eq:sm_expcone}. In the variables $(c_\pi,u_\pi=c_\pi s_\pi)$ its feasible set is convex, and a qubit permutation maps a solution to a solution, since $p(z)$ depends only on $|z|$. So the average of the solution over all permutations is a solution, invariant under every permutation. It is symmetric: two partitions of the same shape are related by a permutation, so they have equal weights, and two blocks of equal size in one $\pi$ are swapped by a permutation that maps $\pi$ to itself, so they have equal tilts. Read off $C_\lambda=O_\lambda c_\pi$ and $s_{\lambda,\ell}$. Then $\sum_\lambda C_\lambda=\sum_\pi c_\pi=|c|$, and Eq.~\eqref{eq:sm_Fsum} gives $\sum_\lambda C_\lambda\mu_\lambda(w)=\sum_{|z|=w}F(z)\le\sum_{|z|=w}p(z)=P_w$.

\emph{From Eq.~\eqref{eq:sm_sym_x} to Eq.~\eqref{eq:sm_expcone}.} Let $(C_\lambda,s_{\lambda,\ell})$ solve Eq.~\eqref{eq:sm_sym_x}, and take the symmetric $(c_\pi,s_\pi)$ it defines. Then $\sum_\pi c_\pi=\sum_\lambda C_\lambda=|c|$, and, since $F(z)$ depends only on $|z|$, Eq.~\eqref{eq:sm_Fsum} gives, for every $z$ of weight $w$, $F(z)=\binom Nw^{-1}\sum_\lambda C_\lambda\mu_\lambda(w)\le\binom Nw^{-1}P_w=p(z)$.

\emph{The formula for $\mu_\lambda(w)$.} Fix $\pi$ of shape $\lambda$. Only block-constant strings contribute. Group them by the number $j_\ell$ of blocks of size $\ell$ that are 1: there are $a_j=\prod_\ell\binom{n_\ell}{j_\ell}$ such strings, each of weight $w(j)$, with $n_\ell-j_\ell$ blocks of size $\ell$ of sign $+1$ and $j_\ell$ of sign $-1$, so $\mu_\pi(z)=e^{\sum_\ell s_{\lambda,\ell}(n_\ell-2j_\ell)}$. Summing over the $j$ with $w(j)=w$ gives the formula. $\square$

For example, we compute $\mu_\lambda(2)$ for $N=5$ and $\lambda=2{+}2{+}1$, with tilt $s_2:=s_{\lambda,2}$ on the two blocks of size 2 and $s_1:=s_{\lambda,1}$ on the block of size 1. First line: take $\pi=\{12\}\{34\}\{5\}$. Of the ten strings of weight 2, only $11000$ and $00110$ are block-constant on $\pi$, with sign vectors $(-1,+1,+1)$ and $(+1,-1,+1)$, so $\mu_\pi(z)=e^{-s_2+s_2+s_1}=e^{s_1}$ on each and $\mu_\lambda(2)=2e^{s_1}$. Second line: weight 2 needs $(j_2,j_1)=(1,0)$, with $a_j=\binom21\binom10=2$ and exponent $s_2(n_2-2j_2)+s_1(n_1-2j_1)=s_1$, so again $\mu_\lambda(2)=2e^{s_1}$.

The program~\eqref{eq:sm_sym_x} has $\sum_\lambda\prod_\ell(n_\ell+1)$ exponential cones, one per term $a_jC_\lambda e^{\sum_\ell s_{\lambda,\ell}(n_\ell-2j_\ell)}$, i.e., per shape $\lambda$ and pattern $j$. A maximal shape has at most one block of size $\le k/2$ (two such blocks could merge), so the count is polynomial in $N$: of degree about $k$ at fixed $k$, since only the $\lceil k/2\rceil$ sizes above $k/2$ recur, and of degree about $2/\alpha$ at $k=\alpha N$ with fixed $\alpha$, since a shape then has fewer than $2/\alpha+1$ blocks. At $N=100$ it is at most $2.1\times10^5$ (at $k=11$), and $8.2\times10^3$ at $k=33$.

\paragraph{Certificates.} Both outcomes of Corollary~2 are certified exactly. A feasible point $(C_\lambda,s_{\lambda,\ell})$, checked in 50-digit arithmetic, proves that a $k$-producible state reproduces the data. Infeasibility is proved by a solution of the dual program
\begin{equation}
\begin{aligned}
\text{find}\quad&\lambda_w\ge0,\ w=0,\dots,N\\
\text{s.t.}\quad&\textstyle\sum_w\lambda_w\,\mu_\lambda(w)\ge1\quad\text{for every maximal shape }\lambda\text{ and all tilts }s_{\lambda,\ell},\\
&\textstyle\sum_w\lambda_wP_w<|c|.
\end{aligned}
\label{eq:sm_sym_dual}
\end{equation}
Indeed, if $(C_\lambda,s_{\lambda,\ell})$ solved Eq.~\eqref{eq:sm_sym_x}, then
\begin{equation*}
|c|=\sum_\lambda C_\lambda\le\sum_\lambda C_\lambda\sum_w\lambda_w\mu_\lambda(w)=\sum_w\lambda_w\sum_\lambda C_\lambda\mu_\lambda(w)\le\sum_w\lambda_wP_w,
\end{equation*}
contradicting the last constraint of Eq.~\eqref{eq:sm_sym_dual}. Its first constraint is checked as for Eq.~\eqref{eq:sm_dual}, with weights $q_j$ on the patterns $j$ of each maximal shape.

\paragraph{Symmetrization.} For any state $\rho$ with Hamming-weight populations $P_w$ and parity amplitude $C=2|\rho(0^N,1^N)|$, the twirl $\mathcal T$ of Lemma~2 keeps the populations and $\rho(0^N,1^N)$ while removing every other off-diagonal entry; averaging over qubit permutations then makes the populations depend only on the weight. Both are mixtures of local unitaries or relabelings, which preserve $k$-producibility. So if $\rho$ is $k$-producible, so is the permutation-invariant single-coherence X state with $(P_w,|c|=C/2)$. Hence Corollary~2 is the optimal test from $(P_w,C)$ alone, and the witnesses of Eq.~\eqref{eq:sm_sym_dual}, $C/2\le\sum_w\lambda_wP_w$, hold for every $k$-producible state.

\paragraph{Population $P_{\rm GHZ}=P_0+P_N$ and coherence only.} With $m=\lceil N/k\rceil$, the data $(P_{\rm GHZ},C)$ are inconsistent with every $k$-producible state iff $C(2^{m-1}-1)>1-P_{\rm GHZ}$. \emph{If:} Lemma~3, which holds for every state, with the uniform weights $y_A=1/(2^{m-1}-1)$ of Sec.~\ref{sm:proof} and $\sqrt{ab}\le(a+b)/2$, gives $C(2^{m-1}-1)\le1-P_{\rm GHZ}$ for every $k$-producible state, since the cut strings carry total population $1-P_{\rm GHZ}$. \emph{Only if:} take $\pi$ with $m$ blocks of size $\le k$. Every nonzero entry of the $k$-producible state $\tau_\pi$ of Eq.~\eqref{eq:sm_tau} is $2^{-m}$, so $C2^{m-1}\tau_\pi$ has coherence $C/2$, weight $C(2^{m-1}-1)$ on the cut strings and $C$ on $\{0^N,1^N\}$. Adding the diagonal remainder, $P_{\rm GHZ}-C\ge0$ on $\{0^N,1^N\}$ (as $C/2\le\sqrt{P_0P_N}\le P_{\rm GHZ}/2$) and $1-P_{\rm GHZ}-C(2^{m-1}-1)\ge0$ on the cut strings, gives a $k$-producible state with the data $(P_{\rm GHZ},C)$. So no test that reads only $(P_{\rm GHZ},C)$ can certify more. This test relaxes Theorem~1 of Hong, Gao and Yan~\cite{HongGaoYan2021}; for $m=2$ it reduces to $F>1/2$.

\section{Noise models and comparison with other criteria}
\label{sm:criteria}

\subsection{White noise and local depolarizing noise}

\paragraph{Noisy states.} Both noise models compared in Fig.~\ref{fig:criteria} and the main text map $\GHZ_N$ to a flip- and permutation-invariant single-coherence X state with coherence $c$ and per-string population $p_w$ depending only on the Hamming weight $w$. White noise: $c=x/2$, $p_w=(1-x)/2^N$ for $0<w<N$, and $p_0=p_N=x/2+(1-x)/2^N$. Local depolarizing (Sec.~\ref{sm:flip}, $\rho\to(1-q)\rho+q\Tr(\rho)\,I/2$ on each qubit): $c=(1-q)^N/2$ and $p_w=\frac12[(1-\frac q2)^{N-w}(\frac q2)^w+(\frac q2)^{N-w}(1-\frac q2)^w]$.

\paragraph{Optimal covering witness.} For local depolarizing noise, Corollary~1 gives the exact depth from the covering LP with weights $\nu_s\sqrt{p_sp_{N-s}}$ on symmetric coverings $\bar y$ (Sec.~\ref{sm:sym}). At $N=100$ I solve it over maximal shapes, rescale the covering to satisfy every shape constraint, and certify optimality by a packing of equal value to relative accuracy $10^{-9}$; thresholds in $q$ are found by bisection.

\paragraph{Quantum Fisher information.} $F_Q[\rho,J]=2\sum_{i,j}(\lambda_i-\lambda_j)^2/(\lambda_i+\lambda_j)\,|\bra iJ\ket j|^2$ over eigenpairs of $\rho$ with $\lambda_i+\lambda_j>0$ [Ref.~\cite{BraunsteinCaves1994}; Ref.~\cite{TothApellaniz2014}, Eq.~(59)]. For $\rho(x)$ and $J_z=\frac12\sum_iZ_i$, $F_Q[\rho(x),J_z]=x^2N^2/[x+(1-x)2^{1-N}]\approx xN^2$ for $x\gg2^{1-N}$, the GHZ case of a known result: mixing any pure state with white noise multiplies its QFI for a collective generator by $x^2/[x+(1-x)2^{1-N}]$ [Ref.~\cite{Hyllus2012}, Eq.~(37)].
Every $k$-producible state obeys $F_Q[\rho,J]\le sk^2+r^2$ with $N=sk+r$, $0\le r<k$, for every local generator $J$ [Ref.~\cite{Hyllus2012}, Eq.~(9); Ref.~\cite{Toth2012}, Eq.~(6)]. Since $Nk-k^2/4\le sk^2+r^2\le Nk$, QFI with $J_z$ certifies $D>k$ for every $k<xN$, and for no $k$ with $Nk-k^2/4\ge xN^2$; so it certifies $D\approx xN$ for small $x$.

\subsection{Local amplitude damping}
\label{sm:damping}

Local amplitude damping of strength $\gamma$ acts on each qubit as
\begin{equation*}
\mathcal E(\rho)=K_0\rho K_0^\dagger+K_1\rho K_1^\dagger,\qquad K_0=\ketbra00+\sqrt{1-\gamma}\,\ketbra11,\qquad K_1=\sqrt\gamma\,\ketbra01.
\end{equation*}
It maps $\GHZ_N$ to a permutation-invariant single-coherence X state with $c=(1-\gamma)^{N/2}/2$ and per-string populations $p_w=\frac12(1-\gamma)^w\gamma^{N-w}$ for $w>0$ and $p_0=\frac12(1+\gamma^N)$, breaking flip symmetry.

\paragraph{Square-root criterion.} Every cut has $\rho(z_A)\rho(\zb_A)=\frac14[\gamma(1-\gamma)]^N$. With an optimal covering, Lemma~3 certifies $D>k$ when $|c|>\frac12Y^*[\gamma(1-\gamma)]^{N/2}$, i.e., when $\gamma<Y^{*-2/N}$; at $N=100$ and $k=25$, $Y^{*2/N}=2.86$ gives $\gamma<0.350$.

\paragraph{Exact thresholds.} For the exact threshold I solve Corollary~2 (Sec.~\ref{sm:sym_x}) with $P_w=\binom Nw p_w$ and $|c|=\frac12(1-\gamma)^{N/2}$. I find the threshold $\gamma^*_k$, above which the state is $k$-producible, by bisection on Eq.~\eqref{eq:sm_sym_x}, certifying each side independently: above $\gamma^*_k$ by a primal solution checked in 50-digit arithmetic (which Corollary~2 turns into a decomposition), and below $\gamma^*_k$ by a solution of Eq.~\eqref{eq:sm_sym_dual}. At $N=100$ and $k=25$ this gives $\gamma^*_{25}=0.497$, against $0.350$ from the square-root criterion.

\section{Experimental data analysis}
\label{sm:experiment}

\paragraph{Tables~\ref{tab:experiment} and~\ref{tab:sm_experiment}.} Rows are the raw public data with $F\le1/2$. For Ref.~\cite{BigCats2025}, the 100-qubit state is the largest with a published full Hamming-weight histogram (their 120-qubit state was characterized by direct fidelity estimation only). The NQUIRE release~\cite{NQUIREdata2026} (described in Ref.~\cite{NQUIRE2026}) has six runs with $Z$-basis counts, on IBM Miami, Pittsburgh and Torino; in each, the benchmark code~\cite{NQUIREcode} measures the parity at phases $\phi_j=j\pi/N$ for $j=1,\dots,N$ (a local $Z$ rotation followed by $X$-basis readout) and the $Z$ basis at $j=0$, with 1038 to 1279 shots per setting. For Refs.~\cite{Omran2019,Monz2011} only $P_{\rm GHZ}$ and $C$ are tabulated, so the optimal test coincides with the uniform covering of Sec.~\ref{sm:sym_x}. No readout mitigation or post-selection is used; the certificates hold under the readout model of Sec.~\ref{sm:readout}; for Ref.~\cite{Omran2019}, whose parity rotation is not a local rotation, I take the published $C$ as given.
\begin{table}[h]
\caption{\textbf{All raw public GHZ data with fidelity $F\le1/2$.} Columns as in Table~\ref{tab:experiment}; NQUIRE runs are labelled by processor and start time (2026).}
\label{tab:sm_experiment}
\centering
\begin{tabular}{lccccc}
\hline\hline
Experiment & $N$ & $F$ & Data & Uniform & This work \\
\hline
IBM (2025) & 100 & 0.07 & histogram & 17 & 29 \\
IBM Miami (03/31 16:48) & 16 & 0.29 & histogram & 6 & 8 \\
IBM Miami (03/31 16:48) & 15 & 0.48 & histogram & 8 & 14 \\
IBM Miami (03/31 17:01) & 16 & 0.35 & histogram & 8 & 8 \\
IBM Miami (03/31 17:01) & 15 & 0.49 & histogram & 8 & 13 \\
IBM Pittsburgh (03/30 12:35) & 29 & 0.40 & histogram & 15 & 15 \\
IBM Pittsburgh (03/30 12:35) & 28 & 0.36 & histogram & 10 & 14 \\
IBM Pittsburgh (03/30 12:35) & 27 & 0.42 & histogram & 14 & 20 \\
IBM Pittsburgh (03/30 14:00) & 29 & 0.33 & histogram & 6 & 7 \\
IBM Pittsburgh (03/30 14:00) & 28 & 0.49 & histogram & 14 & 26 \\
IBM Pittsburgh (03/30 14:00) & 27 & 0.47 & histogram & 14 & 25 \\
IBM Torino (03/29 23:44) & 23 & 0.32 & histogram & 8 & 12 \\
IBM Torino (03/29 23:44) & 21 & 0.39 & histogram & 11 & 15 \\
IBM Torino (03/29 23:44) & 20 & 0.39 & histogram & 10 & 16 \\
IBM Torino (03/29 23:44) & 19 & 0.40 & histogram & 10 & 15 \\
IBM Torino (03/31 11:26) & 23 & 0.32 & histogram & 12 & 16 \\
IBM Torino (03/31 11:26) & 21 & 0.36 & histogram & 11 & 15 \\
IBM Torino (03/31 11:26) & 20 & 0.39 & histogram & 10 & 16 \\
IBM Torino (03/31 11:26) & 19 & 0.41 & histogram & 10 & 15 \\
IBM Torino (03/31 11:26) & 16 & 0.47 & histogram & 8 & 14 \\
Monz et al. (2011) & 12 & 0.47 & $P_{\rm GHZ}$, $C$ & 6 & 6 \\
Omran et al. (2019) & 20 & 0.40 & $P_{\rm GHZ}$, $C$ & 10 & 10 \\
Omran et al. (2019) & 16 & 0.46 & $P_{\rm GHZ}$, $C$ & 8 & 8 \\
\hline\hline
\end{tabular}

\end{table}

\paragraph{Statistics.} Every certified depth holds at one-sided $3\sigma$: if the prepared state were $k$-producible, data certifying $D>k$ would occur with probability at most $0.135\%$, the Gaussian tail beyond $3\sigma$. To get there I make every input to Corollary~2 pessimistic and solve it once. The coherence $C/2$ is replaced by a lower bound, its estimate minus a multiple of its standard error (a normal approximation, valid for many shots). Each population with $w<a$ or $w>N-a$ is replaced by an upper bound: the largest value for which a count as low as the one recorded still has probability at least that bound's share of the $0.135\%$. It uses the binomial distribution directly, without a normal approximation (Clopper--Pearson~\cite{ClopperPearson1934}; see Ref.~\cite{Thulin2014}, Eq.~(5)). The middle weights $a\le w\le N-a$ hold few counts each, so I bound only their total and let the $k$-producible state distribute it among them freely. The $0.135\%$ is split evenly among the values $a=3$, 5, 8, 12, 16, 20 and $\lfloor N/2\rfloor$ tried, and each share evenly among that value's $2a+2$ bounds. Since the chance that at least one of several bounds fails is at most the sum of their chances (the union, or Bonferroni, bound), all bounds hold together with probability at least $99.865\%$. Lowering $|c|$ and raising the populations only loosen Eq.~\eqref{eq:sm_sym_x}, so if the pessimistic program is infeasible, every state compatible with the bounds has $D>k$. The certificate is a solution of Eq.~\eqref{eq:sm_sym_dual} that is constant on the middle weights and valid for all inputs within the bounds, so finding it from the same data introduces no bias. For $(P_{\rm GHZ},C)$-only rows, I require the margin $C(2^{m-1}-1)-(1-P_{\rm GHZ})$ of the test $C(2^{m-1}-1)>1-P_{\rm GHZ}$ to exceed three times its standard error from the published $1\sigma$ errors, $[(2^{m-1}-1)^2\sigma_C^2+\sigma_{P_{\rm GHZ}}^2]^{1/2}$. The uniform-weight column for the histogram rows applies the same test, with the binomial $\sigma_{P_{\rm GHZ}}=[P_{\rm GHZ}(1-P_{\rm GHZ})/n]^{1/2}$ for $n$ shots; for IBM 100 qubits ($n=40\,000$) it gives 17, equal to the point value.

\paragraph{Point-estimate tightness.} At the IBM point estimate a solution of Eq.~\eqref{eq:sm_sym_x} for $k=34$, checked in 50-digit arithmetic, shows that the permutation-invariant single-coherence X state with the measured data is 34-producible. No criterion that reads only $P_w$ and $C$ can therefore certify $D\geq35$ from these data.

\paragraph{Coherence.} $C$ is the amplitude of the frequency-$N$ Fourier component of the parity signal, to which only $\rho(0^N,1^N)$ contributes. For Ref.~\cite{BigCats2025}, it is fitted to the parity at the 202 equally spaced phases. For Ref.~\cite{NQUIREdata2026}, $C=\frac1N\sum_{j=1}^N(-1)^j\langle M_j\rangle$ from the parities $M_j$ at $\phi_j=j\pi/N$~\cite{Guhne2007}, which equals $2\,\mathrm{Re}\,\rho(0^N,1^N)$ and thus cannot overestimate $2|\rho(0^N,1^N)|$. For Refs.~\cite{Monz2011,Omran2019}, I use the published value; Ref.~\cite{Omran2019} prepares $(\ket{0101\cdots}+\ket{1010\cdots})/\sqrt2$, which a local $X$ on every other atom maps to $\GHZ_N$ without changing the depth.

\subsection{Raw data and the readout model}
\label{sm:readout}

\paragraph{Readout model.} I assume that readout is an ideal measurement followed by independent bit flips on each qubit $j$, $0\to1$ with probability $a_j$ and $1\to0$ with probability $b_j$, both $<1/2$ and the same in every setting; that each parity setting is an ideal local rotation followed by this readout; and that the population and parity runs prepare the same state (for Ref.~\cite{BigCats2025} they are separate jobs). Gate errors of the rotation layer are not covered.

\paragraph{Raw data certify the prepared state.} Let $\rho$ be the state the device prepares, whatever its noise, and let $P_w$ and $C_{\rm raw}$ be computed directly from the recorded bit strings, readout errors included. To certify $\rho$ from them, I write the bit flips as a fictitious local channel $\mathcal E=\bigotimes_j\mathcal E_j$ followed by ideal readout, with Kraus operators $\sqrt{1-a_j}\ketbra00+\sqrt{1-b_j}\ketbra11$, $\sqrt{a_j}\ketbra10$ and $\sqrt{b_j}\ketbra01$. It gives $|\mathcal E(\rho)(0^N,1^N)|=\prod_j\sqrt{(1-a_j)(1-b_j)}\,|\rho(0^N,1^N)|$. In a parity setting, where the flips act after the rotation, they map $Z_j\to(1-a_j-b_j)Z_j+(b_j-a_j)I$, and only the product of all $N$ factors $1-a_j-b_j$ reaches frequency $N$, so $C_{\rm raw}=\prod_j(1-a_j-b_j)\,2|\rho(0^N,1^N)|\le2|\mathcal E(\rho)(0^N,1^N)|$, since $(1-a-b)^2\le(1-a)(1-b)$ for $a,b\le1/2$. The certificate thus concerns $\mathcal E(\rho)$, not $\rho$. Its populations are exactly the raw $P_w$, and its coherence is at least $C_{\rm raw}/2$. The populations of $\rho$ itself differ, since the flips change them, but they are never needed. Since understating the coherence can only hide depth, a certificate from the raw data gives $D(\mathcal E(\rho))>k$, and since a local channel cannot increase the depth, $D(\rho)>k$. Measurement twirling~\cite{BigCats2025} removes the bias $b_j-a_j$ but keeps the factor $1-a_j-b_j$, so this holds with or without it.

\end{document}